\documentclass[12pt,a4paper,aps,nofootinbib]{article}
\usepackage{amsmath,amssymb,amsfonts,amsthm,bm,cancel,wasysym}
\usepackage{epsfig,graphics,graphicx,epstopdf,caption,subcaption}
\usepackage{float}
\usepackage[numbers,sort&compress]{natbib}
\graphicspath{{./}{Charts/}}
\usepackage{array,booktabs,multirow}
\usepackage[table]{xcolor}
\usepackage{hyperref}
\usepackage{rotating}
\usepackage{pifont}
\usepackage{comment}

\usepackage[symbol]{footmisc}
\renewcommand{\thefootnote}{\fnsymbol{footnote}}

\hypersetup{pageanchor=false}


\begin{document}

\begin{center}

{\Large {\bf Alleviating the Hubble tension with new $\alpha$-attractor early dark energy}}\\

\vspace*{0.75cm}

{Quan Zhou\footnote{quan.zhou@stu.cqu.edu.cn} and Sibo Zheng\footnote{sibozheng.zju@gmail.com}}\\

\vspace{0.5cm}
{School of Physics, Chongqing University, Chongqing 401331, China}
\end{center}
\vspace{.5cm}

\begin{abstract}
\noindent
We consider a new $\alpha$-attractor early dark energy (EDE), 
in which the scalar potential shares
the same $\phi^6$ behavior near the minimum but differs at
large field values compared to axion-like EDE with the same index of $n=3$.
We solve the EDE background and linear perturbation equations, 
and constrain it using datasets of Planck CMB, DESI DR2 BAO, and Pantheon+, with and without the local H0DN measurement.
The Bayesian analysis shows that with (without) H0DN, 
the model yields a value of $H_0=72.34\pm0.66 (69.43^{+0.70}_{-1.22})\,\mathrm{km\,s^{-1}\,Mpc^{-1}}$ at $68\%$ confidence level,
with statistical measure values of $\Delta\mathrm{AIC}=-33.41$ and $\ln\mathrm{BF}=+12.89$ relative to the $\Lambda$CDM.
A complementary profile likelihood analysis on the model for the datasets without H0DN gives a value of $H_0=70.16^{+1.02}_{-0.88}\,\mathrm{km\,s^{-1}\,Mpc^{-1}}$ at $68\%$ confidence level. 
These results suggest that the $\alpha$-attractor EDE model is a strong competitor to the axion-like EDE model.
\end{abstract}

\renewcommand{\thefootnote}{\arabic{footnote}}
\setcounter{footnote}{0}
\thispagestyle{empty}
\newpage
\setcounter{page}{1}
\hypersetup{pageanchor=true}

\section{Introduction}
\label{intro}

The Hubble tension is a discrepancy between the value of the Hubble constant inferred from early-time observations and that obtained from local distance measurements \cite{Verde:2019ivm,DiValentino:2020zio,DiValentino:2021izs,Shah:2021onj,Verde:2023lmm} within a cosmological model.
Assuming flat $\Lambda$CDM,  a combination of Planck, ACT, and SPT cosmic microwave background (CMB) power-spectrum and lensing data gives $H_0=67.19\pm0.38\,\mathrm{km\,s^{-1}\,Mpc^{-1}}$ \cite{SPT-3G:2025bzu} at 68$\%$ confidence level (CL). 
On the other hand, local determinations yield higher 68$\%$ CL values of $H_0=73.17\pm0.86\,\mathrm{km\,s^{-1}\,Mpc^{-1}}$ \cite{Riess:2021jrx,Breuval:2024lsv} from the updated SH0ES distance ladder and of $H_0=73.50\pm0.81\,\mathrm{km\,s^{-1}\,Mpc^{-1}}$ \cite{H0DN:2025lyy} from the Local Distance Network (H0DN) respectively.
 The difference between the CMB and H0DN values points to a tension of  order $7\sigma$.

This discrepancy has initiated extensive studies of possible systematic effects
\cite{Efstathiou:2020,Mortsell:2022,Kenworthy:2022,Camarena:2022,Wojtak:2022,Riess:2023,Giani:2024,Wojtak:2024,Freedman:2025,Perivolaropoulos:2024,Riess:2025,Hogas:2026} in local distance measurements and extensions \cite{Mortsell:2018mfj,Vagnozzi:2018jhn,Yang:2018euj,Guo:2018ans,Kreisch:2019yzn,Vagnozzi:2019ezj,DiValentino:2019jae,Krishnan:2020obg,Alestas:2020mvb,Jedamzik:2020krr,Sekiguchi:2020teg,Krishnan:2021dyb,Akarsu:2021fol,Ren:2022aeo,Nojiri:2022ski,Banerjee:2022ynv,Giare:2024smz,Lynch:2024hzh,Toda:2024ncp,Escamilla:2024xmz,RoyChoudhury:2024wri,Zhou:2025ikl,Wang:2025dzn,Kumar:2025obb,Hogas:2025mii,Pantos:2026rpe,Zhou:2026jmn} beyond the $\Lambda$CDM.  
The extensions are however tightly constrained by Baryon acoustic oscillation (BAO) measurements and the uncalibrated Type Ia supernova Hubble diagram, which suggest that modifications \cite{Bernal:2016gxb,Lemos:2018smw,Aylor:2018drw,Knox:2019rjx,Arendse:2019hev,Cai:2021weh,Keeley:2022ojz,Jiang:2024xnu,Zhou:2025kws,Pedrotti:2025ccw} to the late-time expansion history after recombination are unable to significantly reduce the Hubble tension.
Instead, the goal of reducing the Hubble tension below $3\sigma$ order can be achieved by altering the early-time expansion history with an early dark energy (EDE) \cite{Karwal:2016vyq,Poulin:2018cxd}, 
see e.g.,\cite{CosmoVerseNetwork:2025alb,Kamionkowski:2022pkx,McDonough:2023qcu,Poulin:2023lkg} for reviews.
For a scalar EDE, Hubble friction initially keeps the scalar field nearly frozen. 
As the expansion rate decreases, it rolls towards the minimum of its potential and subsequently oscillates. 

A well-known example is the axion-like EDE (axEDE) with potential $V(\phi)=m^2f^2[1-\cos(\phi/f)]^n$\cite{Poulin:2018dzj,Poulin:2018cxd,Smith:2019ihp}. Near the minimum of potential $V\propto|\phi|^{2n}$, sufficiently rapid
oscillations give an average equation of state $\overline{w}=(n-1)/(n+1)$ and an energy density that scales as $a^{-6n/(n+1)}$. 
For $n\geq 3$, the field dilutes faster than radiation. The potential away from the minimum affects the transition
out of the frozen regime and the evolution of perturbations, making it relevant to the observational constraints
\cite{Poulin:2018dzj,Smith:2019ihp}.

In this work, we consider an alternative construction of EDE based upon the $\alpha$-attractor framework,  
as developed in the context of supergravity \cite{Kallosh:2013hoa,Ferrara:2013rsa,Kallosh:2013yoa}.
Previously, $\alpha$-attractors have been applied to inflation \cite{Kallosh:2015lwa,Linde:2018hmx}, late-time DE \cite{Linder:2015qxa,Garcia-Garcia:2018hlc,LinaresCedeno:2019bgo} and even EDE \cite{Braglia:2020bym,Ye:2020oix,Wang:2026xws,Brissenden:2023}.
Different from the potentials analyzed in \cite{Braglia:2020bym,Ye:2020oix,Wang:2026xws,Brissenden:2023}, 
we will consider a new $\alpha$-attractor EDE ($\alpha$-EDE) with the following potential 
\begin{equation}
  V(\phi)=V_0\sin^{2n}\!\left[
    \frac{\pi}{2}\tanh\!\left(
      \frac{\phi}{\sqrt{6\alpha}M_P}
    \right)
  \right],
  \label{eq:potential_intro}
\end{equation}
where $M_P$ is the reduced Planck mass, $V_0$ sets the potential scale, and $\alpha>0$ sets the
characteristic field scale. The potential approaches $V_0$ at large $|\phi|$ and behaves as $V\propto|\phi|^{2n}$ near the origin.
It thus shares the power-law limit of axEDE with the same value of $n$, 
but differs from the axEDE  in the transition from the plateau to the origin of the potential.

The remainder of this paper is organized as follows. Section~\ref{model} presents the model and its background dynamics.
Section~\ref{numerics} describes the numerical methods, datasets, and statistical measures. 
Section~\ref{discussion} presents the Bayesian numerical results of $\alpha$-EDE model,
and compares these results with those of axEDE using the same data combinations: Planck CMB measurements, DESI DR2 BAO,
and Pantheon+ supernovae, with and without the local H0DN measurement. We also supplement the Bayesian parameter inference with a profile-likelihood analysis of $H_0$. Our analysis will clearly illustrate a key point that the $\alpha$-EDE model is a strong competitor to the axEDE model addressing the Hubble tension.  Finally, we conclude in Section~\ref{con}.

\section{Early dark energy from \texorpdfstring{$\alpha$}{alpha}-attractors}
\label{model}

We consider a scalar field $\varphi$ with the noncanonical Lagrangian
\begin{equation}
  \mathcal{L}_{\varphi}
  =-\frac{1}{2}\frac{(\partial\varphi)^2}
  {[1-\varphi^2/(6\alpha M_P^2)]^2}
  -V_0\sin^{2n}\!\left(\frac{\pi\varphi}{2\sqrt{6\alpha}M_P}\right),
  \label{eq:noncanonical}
\end{equation}
where $\alpha>0$ and $|\varphi|<\sqrt{6\alpha}M_P$.
We define the canonically normalized field \cite{Brissenden:2023} as
\begin{equation}
  \frac{d\phi}{d\varphi}
  =\frac{1}{1-\varphi^2/(6\alpha M_P^2)},
  \qquad
  \phi=\sqrt{6\alpha}M_P\operatorname{artanh}
  \!\left(\frac{\varphi}{\sqrt{6\alpha}M_P}\right),
  \label{eq:field_map}
\end{equation}
with $\phi=0$ at $\varphi=0$.
Writing $\Theta\equiv\phi/(\sqrt{6\alpha}M_P)$ that gives
$\varphi=\sqrt{6\alpha}M_P\tanh\Theta$, one finds
\begin{equation}
\begin{aligned}
  \mathcal{L}_{\phi}&=-\frac{1}{2}(\partial\phi)^2-V(\phi),\\
  V(\phi)&=V_0\sin^{2n}\!\left(\frac{\pi}{2}\tanh\Theta\right).
\end{aligned}
\label{eq:potential_model}
\end{equation}
In the large field regime with $|\phi|\to\infty$, the potential approaches $V_0$. 
Near $\phi=0$, $V(\phi)\simeq V_0(\pi/2)^{2n}|\Theta|^{2n}$, reproducing the local
power-law behaviour of axEDE with the same value of $n$.

The homogeneous field obeys the Klein--Gordon equation,
\begin{equation}
  \ddot\phi+3H\dot\phi+V_{,\phi}=0,
  \label{eq:kg}
\end{equation}
with energy density and pressure
\begin{equation}
  \rho_\phi=\frac{1}{2}\dot\phi^2+V(\phi),
  \qquad
  P_\phi=\frac{1}{2}\dot\phi^2-V(\phi),
  \label{eq:rho_pressure}
\end{equation}
where dots denote derivatives with respect to cosmic time, $H$ is the Hubble
rate, and $V_{,\phi}=dV/d\phi$. Initially, the Hubble friction term in Eq.(\ref{eq:kg}) keeps the
field approximately frozen at $\Theta_i$, with
$w_\phi\equiv P_\phi/\rho_\phi\simeq-1$.
As the expansion rate decreases, the scalar field rolls towards the minimum.
Going through rapid oscillations in the power-law regime,
the cycle-averaged equation of state and energy density are given by \cite{Turner:1983he}
\begin{equation}
  \langle w_\phi\rangle=\frac{n-1}{n+1},
  \qquad
  \langle\rho_\phi\rangle\propto a^{-6n/(n+1)}.
  \label{eq:oscillations}
\end{equation}
Eq.(\ref{eq:oscillations}) is valid when the oscillation frequency is much larger
than $H$. For $n=3$,  we have $\langle w_\phi\rangle=1/2$ and
$\langle\rho_\phi\rangle\propto a^{-9/2}$, implying that the EDE dilutes
faster than radiation.

\begin{figure}
  \centering
  \includegraphics[width=\textwidth]{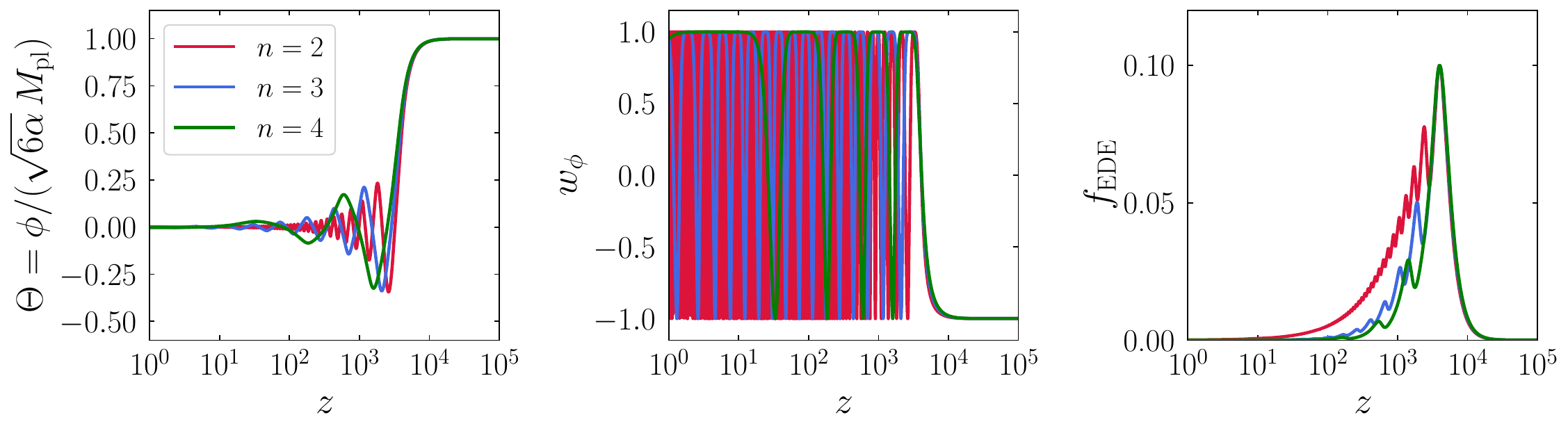}
  \caption{Evolution of $\Theta$ (left), $w_\phi$ (middle) and $f_{\rm EDE}$
as function of $z$ for a set of phenomenological values $\Theta_i=1.0$, $f_{\rm EDE}(z_c)=0.1$, $\log_{10}z_c=3.6$ and 
three different values of $n=\{2,3,4\}$.}
  \label{background}
\end{figure}

In practical numerical analysis on the EDE, 
it is more convenient to adopt phenomenological parameters including fractional energy density $f_{\rm EDE}(z)$ and redshift $z_c$ at which this fraction peaks as
\begin{equation}
 f_{\rm EDE}(z)\equiv\frac{\rho_\phi(z)}{\rho_{\rm tot}(z)},
  \qquad
 f_{\rm EDE}(z_c)=\max\{f_{\rm EDE}(z)\},
  \label{eq:parameters}
\end{equation}
rather than using the model parameters $V_0$ and $\alpha$,\footnote{For a set of explicit values of $\Theta_i$, $f_{\rm EDE}$, and $z_c$, 
we use a shooting algorithm \cite{Smith:2019ihp,Agrawal:2019lmo} to determine $V_0$ and $\alpha$.
} where $\rho_{\rm tot}$ includes all energy components.
Numerically solving Eqs.(\ref{eq:kg}) and (\ref{eq:rho_pressure}), 
we show in Fig.\ref{background} the evolution of $\Theta$ (left), $w_\phi$ (middle) and $f_{\rm EDE}$
as function of $z$ for a set of phenomenological values $\Theta_i=1.0$, $f_{\rm EDE}(z_c)=0.1$, $\log_{10}z_c=3.6$ and 
three different values of $n=\{2,3,4\}$.

Consider that the axEDE model with $n=3$ has emerged as one of the most successful models for alleviating the Hubble tension by comparing it with other solutions \cite{Schoneberg:2021qvd,Khalife:2023qbu,Schoneberg:2026h0w}, we will compare the $\alpha$-EDE model to the axEDE model with the same value of $n=3$.
In this sense, the two models share the same small-amplitude power-law limit and averaged equation of state, but the shapes of the two potentials are different away from the minimum.
We will address the question whether the $\alpha$-EDE model can compete with the axEDE model in terms of reducing the Hubble tension.

\section{Numerical setup}
\label{numerics}
In this section we introduce the numerical methods, parameter priors, and
statistical metrics to measure the goodness of the fits of $\Lambda$CDM, axEDE and $\alpha$-EDE.

\subsection{Method}
\label{method}

We implement the model in \texttt{CLASS\_EDE}\footnote{\url{https://github.com/mwt5345/class_ede}} \cite{Hill:2020osr},
an extension of the Boltzmann solver \texttt{CLASS} \cite{Lesgourgues:2011re,Blas:2011rf}. 
The scalar-field background and linear perturbations are evolved by solving the Klein--Gordon equations directly, without an effective
fluid approximation. We sample the posterior distributions with the Metropolis--Hastings
Markov chain Monte Carlo (MCMC) algorithm in \texttt{Cobaya} \cite{Torrado:2020dgo,cobaya2019}.
For each model under consideration, we run several independent chains and require $R-1<0.03$ according to the Gelman--Rubin convergence criterion \cite{Gelman:1992zz}. 
We obtain marginalized constraints and two-dimensional credible contours with \texttt{GetDist} \cite{Lewis:2019xzd}.

Consider that Bayesian results may be sensitive to prior-volume effects
\cite{Smith:2020rxx,Herold:2021ksg,Gomez-Valent:2022hkb,Reeves:2022aoi,Efstathiou:2023fbn},
we complement the marginalized posteriors with a profile-likelihood analysis of $H_0$ using \texttt{Prospect}\footnote{\url{https://github.com/AarhusCosmology/prospect_public}} \cite{Holm:2023uwa}, which helps us assess the impact of marginalization on the inferred value of $H_0$.

\subsection{Parameters and priors}
\label{priors}

All three models share the six cosmological parameters
$\{H_0,\omega_b,\omega_c,\ln(10^{10}A_s),n_s,\tau_{\rm reio}\}$.
With the fixed value of $n=3$, the two EDE models contain three additional parameters beyond the $\Lambda$CDM:
$\Theta_i$,  $f_{\rm EDE}$ and $\log_{10}z_c$. We use the uniform priors in
Table~\ref{tab:ede_priors},
where the two EDE models share the same prior ranges of $f_{\rm EDE}$ and $\log_{10}z_c$ but have different definitions and ranges of $\Theta_i$.

\begin{table}[htbp]
  \centering
  \begin{tabular}{lcc}
    \toprule
    Parameter & $\alpha$-EDE & axEDE \\
    \midrule
    $\Theta_i$ & $\mathcal{U}(0.01,2.0)$ & $\mathcal{U}(0.01,3.14)$ \\
    $f_{\rm EDE}$ & $\mathcal{U}(0.0001,0.3)$ & $\mathcal{U}(0.0001,0.3)$ \\
    $\log_{10}z_c$ & $\mathcal{U}(3.0,4.0)$ & $\mathcal{U}(3.0,4.0)$ \\
    \bottomrule
  \end{tabular}
  \caption{Uniform priors for the EDE parameters.
  The initial field variable is $\Theta_i=\phi_i/(\sqrt{6\alpha}M_P)$
  for the $\alpha$-EDE model and $\Theta_i=\phi_i/f$ for the axEDE model, respectively.}
  \label{tab:ede_priors}
\end{table}

\subsection{Datasets}
\label{datasets}

We use the following observations:
\begin{itemize}
\item \textbf{CMB}: Planck 2018 low-$\ell$ temperature and polarization
\cite{Planck:2019nip}, the high-$\ell$ TT, TE, and EE likelihood from
NPIPE CamSpec \cite{Rosenberg:2022sdy}, and Planck 2018 CMB lensing
\cite{Planck:2018lbu}.
\item \textbf{BAO}: The isotropic and anisotropic BAO distance
measurements from DESI DR2 \cite{DESI:2025zgx}.
\item \textbf{SN}: The uncalibrated Pantheon+ Type Ia supernova
distance moduli \cite{Brout:2022vxf,Scolnic:2021amr}, which constrain
relative distances without setting the absolute distance scale.
\item \textbf{H0DN}: The local measurement
$H_0=73.50\pm0.81\,\mathrm{km\,s^{-1}\,Mpc^{-1}}$
\cite{H0DN:2025lyy}.
\end{itemize}

Denoting by $\mathcal{D}$ the CMB+BAO+SN combination, we analyze both $\mathcal{D}$ and $\mathcal{D}+\mathrm{H0DN}$.
The two data combinations allow us to distinguish the cosmological
constraints with and without the local measurement. 

\subsection{Statistical metrics}
\label{metrics}
Assessing the EDE model involves two separate questions: how much of the Hubble tension is resolved, and how well the model fits the datasets compared with the $\Lambda$CDM. The answers to the two questions are not necessary correlated, 
as a model can ease the tension while fit the data poorly. We therefore adopt several complementary metrics defined as below rather than rely on a single statistic.

\noindent\textbf{Gaussian tension.}
The Gaussian tension compares the posterior means and variances of
$H_0$ \cite{Raveri:2018wln,Raveri:2021wfz},
\begin{equation}
  \Delta_{\rm Gauss}
  =\frac{|\mu_{\mathcal{D}}-\mu_{\mathrm{H0DN}}|}
  {\sqrt{\sigma_{\mathcal{D}}^2+\sigma_{\mathrm{H0DN}}^2}}.
\end{equation}
Here $\mu$ and $\sigma$ denote the mean and standard deviation of each distribution, respectively.
This expression provides a useful reference, but does not capture the full shape of a non-Gaussian posterior.

\noindent\textbf{DMAP tension.}
We use the difference-of-maximum-a-posteriori (DMAP) tension measure
in its minimum-$\chi^2$ form
\cite{Raveri:2018wln,Raveri:2021wfz,Schoneberg:2026h0w},
\begin{equation}
  \Delta_{\rm DMAP}
  =\sqrt{\chi^2_{\min,\mathcal{D}+\mathrm{H0DN}}
  -\chi^2_{\min,\mathcal{D}}}.
\end{equation}
The standalone H0DN term has its minimum set to zero. 
So this quantity measures the loss of fit when the two constraints are
combined. It depends on the best-fit likelihoods rather than the
posterior volume. For independent Gaussian constraints with
uninformative priors, it reduces to the Gaussian tension.
Here we use it as a one-parameter equivalent significance for the
additional $H_0$ constraint.

\noindent\textbf{Parameter-shift tension.}
For two independent one-dimensional distributions $p_{\mathcal{D}}(\theta)$ and
$p_{\mathrm{H0DN}}(\theta)$, with $\theta=H_0$, the difference
$\Delta\theta=\theta-\theta'$ has probability density
\begin{equation}
  p(\Delta\theta)=\int p_{\mathcal{D}}(\theta)
  p_{\mathrm{H0DN}}(\theta-\Delta\theta)\,d\theta.
\end{equation}
We quantify the displacement from zero by
\begin{equation}
  p_{\rm shift}
  =\int_{p(\Delta\theta)>p(0)}
  p(\Delta\theta)\,d\Delta\theta,
  \qquad
  \Delta_{\rm shift}=\sqrt{2}\,\mathrm{erf}^{-1}(p_{\rm shift}).
\end{equation}
The first quantity is the probability mass at densities higher than
the density at zero shift; the second expresses it as an equivalent
one-dimensional Gaussian significance
\cite{Raveri:2021wfz,Leizerovich:2023qqt,Schoneberg:2026h0w}.
$\Delta_{\rm shift}$ retains the non-Gaussian shape of the marginalized
$H_0$ posterior and reduces to $\Delta_{\rm Gauss}$ for Gaussian
distributions.
We evaluate it with \texttt{tensiometer}\footnote{\url{https://github.com/mraveri/tensiometer}}
\cite{Raveri:2018wln,Raveri:2019gdp}.

\noindent\textbf{Akaike information criterion.}
The Akaike information criterion (AIC) balances the goodness of fit
against the number of free parameters $ \mathcal{N}$ beyond the $\Lambda$CDM, following \cite{Akaike:1974vps},
\begin{equation}
  \mathrm{AIC}=\chi^2_{\min}+2 \mathcal{N},
    \label{eq:N}
\end{equation}
Using Eq.(\ref{eq:N}) we define
\begin{equation}
  \Delta\mathrm{AIC}
  =\mathrm{AIC}_{\rm model}-\mathrm{AIC}_{\Lambda\mathrm{CDM}}
  =\Delta\chi^2_{min}+2\Delta \mathcal{N},
\end{equation}
where $\Delta\chi^2_{min}$ is the difference in minimum $\chi^2$ relative
to the $\Lambda$CDM and $\Delta \mathcal{N}=3$ for each of the two EDE models.
Negative $\Delta\mathrm{AIC}$ favors the extended model.
We regard $\Delta\mathrm{AIC}<-10$ \cite{Schoneberg:2026h0w} as strong support for the EDE.

\noindent\textbf{Bayes factor.}
The Bayesian evidence averages the likelihood over the parameter prior,
\begin{equation}
  \mathcal{Z}=\int\mathcal{L}(\boldsymbol{\theta})
  \pi(\boldsymbol{\theta})\,d\boldsymbol{\theta},
\end{equation}
where $\boldsymbol{\theta}$ is the parameter vector,
$\mathcal{L}(\boldsymbol{\theta})$ is the likelihood of the data
given the parameters and the model, and $\pi(\boldsymbol{\theta})$
is the normalized prior probability density of those parameters.
We compare the EDE models with the $\Lambda$CDM as
\begin{equation}
  \ln\mathrm{BF}
  =\ln\mathcal{Z}_{\rm model}
  -\ln\mathcal{Z}_{\Lambda\mathrm{CDM}}.
\end{equation}
Positive value favors the EDE model.
We use \texttt{MCEvidence}\footnote{\url{
		https://github.com/yabebalFantaye/MCEvidence}} \cite{Heavens:2017afc} to estimate $\ln\mathrm{BF}$ from the MCMC chains,
and interpret $\ln\mathrm{BF}>5$ \cite{Trotta:2008qt} as strong evidence for the EDE.

\section{Results and discussions}
\label{discussion}

Tables~\ref{tab:params_noh0} and~\ref{tab:params_h0} summarize the cosmological and model 
parameter constraints for the datasets of $\mathcal{D}$ and
$\mathcal{D}+\mathrm{H0DN}$, respectively. 
In the case of $\mathcal{D}$,
the $\alpha$-EDE model yields
$H_0=69.43^{+0.70}_{-1.22}\,\mathrm{km\,s^{-1}\,Mpc^{-1}}$,
compared to $H_0=69.32^{+0.63}_{-1.12}\,\mathrm{km\,s^{-1}\,Mpc^{-1}}$ in the axEDE model and $H_0=68.13\pm0.28\,\mathrm{km\,s^{-1}\,Mpc^{-1}}$ in the $\Lambda$CDM respectively. 
Both of the two EDE models give rise to higher values of $H_0$ relative to the $\Lambda$CDM, 
but these values remain below the H0DN value of $H_0$.
In the case of $\mathcal{D}+\mathrm{H0DN}$,
including H0DN uplifts the inferred expansion rate to
$H_0=72.34\pm0.66\,\mathrm{km\,s^{-1}\,Mpc^{-1}}$ in the $\alpha$-EDE model
and $H_0=72.06^{+0.67}_{-0.68}\,\mathrm{km\,s^{-1}\,Mpc^{-1}}$
in the axEDE model, respectively.
These values are consistent with the larger values of the peak fractions 
in Table~\ref{tab:params_h0} relative to Table~\ref{tab:params_noh0}.

\begin{table}
	\centering
	\footnotesize
	\setlength{\tabcolsep}{6pt}
	\renewcommand{\arraystretch}{1.2}
	\begin{tabular}{@{}lccc@{}}
		\toprule[1.2pt]
		Parameter & $\Lambda$CDM & \textcolor{red!80!black}{$\alpha$-EDE} & \textcolor{blue!80!black}{axEDE} \\
		\midrule
		\rowcolor{gray!8}
		$f_{\rm EDE}$ & $--$ & $0.0449(0.0849)^{+0.0144}_{-0.0448}$ & $0.0420(0.0786)^{+0.0122}_{-0.0419}$ \\
		\rowcolor{gray!8}
		$\log_{10} z_c$ & $--$ & $3.634(3.717)^{+0.221}_{-0.170}$ & $3.604(3.776)^{+0.189}_{-0.188}$ \\
		\rowcolor{gray!8}
		$\Theta_i$ & $--$ & $0.970(0.957)^{+0.239}_{-0.219}$ & $2.336(2.929)^{+0.804}_{-0.014}$ \\
		\midrule
		$H_0$ & $68.13(68.11)^{+0.28}_{-0.28}$ & $69.43(70.54)^{+0.70}_{-1.22}$ & $69.32(70.29)^{+0.63}_{-1.12}$ \\
		$\omega_b$ & $0.022312(0.022290)^{+0.000124}_{-0.000125}$ & $0.022370(0.022390)^{+0.000170}_{-0.000172}$ & $0.022405(0.022566)^{+0.000157}_{-0.000180}$ \\
		$\omega_c$ & $0.11776(0.11785)^{+0.00062}_{-0.00062}$ & $0.12235(0.12626)^{+0.00238}_{-0.00415}$ & $0.12205(0.12528)^{+0.00217}_{-0.00392}$ \\
		$\ln(10^{10}A_s)$ & $3.0467(3.0405)^{+0.0144}_{-0.0144}$ & $3.0521(3.0613)^{+0.0151}_{-0.0148}$ & $3.0533(3.0545)^{+0.0143}_{-0.0161}$ \\
		$n_s$ & $0.9678(0.9655)^{+0.0033}_{-0.0034}$ & $0.9747(0.9812)^{+0.0058}_{-0.0077}$ & $0.9746(0.9854)^{+0.0053}_{-0.0079}$ \\
		$\tau_{\rm reio}$ & $0.0587(0.0566)^{+0.0068}_{-0.0075}$ & $0.0577(0.0613)^{+0.0067}_{-0.0074}$ & $0.0582(0.0579)^{+0.0067}_{-0.0075}$ \\
		$S_8$ & $0.8097(0.8073)^{+0.0080}_{-0.0079}$ & $0.8178(0.8263)^{+0.0099}_{-0.0102}$ & $0.8188(0.8239)^{+0.0098}_{-0.0111}$ \\
		\bottomrule[1.2pt]
	\end{tabular}
	\caption{Parameter constraints from the datasets of $\mathcal{D}$.
Entries give posterior means and $68\%$ credible intervals, with
best-fit values in parentheses.}
	\label{tab:params_noh0}
\end{table}

\begin{table}
	\centering
	\footnotesize
	\setlength{\tabcolsep}{6pt}
	\renewcommand{\arraystretch}{1.2}
	\begin{tabular}{@{}lccc@{}}
		\toprule[1.2pt]
		Parameter & $\Lambda$CDM & \textcolor{red!80!black}{$\alpha$-EDE} & \textcolor{blue!80!black}{axEDE} \\
		\midrule
		\rowcolor{gray!8}
		$f_{\rm EDE}$ & $--$ & $0.1264(0.1366)^{+0.0191}_{-0.0193}$ & $0.1232(0.1150)^{+0.0201}_{-0.0203}$ \\
		\rowcolor{gray!8}
		$\log_{10} z_c$ & $--$ & $3.650(3.688)^{+0.088}_{-0.126}$ & $3.621(3.723)^{+0.068}_{-0.109}$ \\
		\rowcolor{gray!8}
		$\Theta_i$ & $--$ & $0.939(0.962)^{+0.048}_{-0.040}$ & $2.787(2.899)^{+0.158}_{-0.051}$ \\
		\midrule
		$H_0$ & $68.68(68.64)^{+0.26}_{-0.26}$ & $72.34(72.68)^{+0.66}_{-0.66}$ & $72.06(71.74)^{+0.67}_{-0.68}$ \\
		$\omega_b$ & $0.022447(0.022484)^{+0.000112}_{-0.000111}$ & $0.022563(0.022519)^{+0.000201}_{-0.000208}$ & $0.022608(0.022615)^{+0.000189}_{-0.000190}$ \\
		$\omega_c$ & $0.11669(0.11687)^{+0.00058}_{-0.00058}$ & $0.13081(0.13177)^{+0.00250}_{-0.00284}$ & $0.13060(0.12905)^{+0.00255}_{-0.00289}$ \\
		$\ln(10^{10}A_s)$ & $3.0528(3.0542)^{+0.0142}_{-0.0158}$ & $3.0683(3.0606)^{+0.0139}_{-0.0164}$ & $3.0681(3.0649)^{+0.0141}_{-0.0153}$ \\
		$n_s$ & $0.9707(0.9689)^{+0.0033}_{-0.0033}$ & $0.9900(0.9926)^{+0.0056}_{-0.0056}$ & $0.9903(0.9892)^{+0.0056}_{-0.0056}$ \\
		$\tau_{\rm reio}$ & $0.0625(0.0636)^{+0.0069}_{-0.0079}$ & $0.0595(0.0564)^{+0.0066}_{-0.0085}$ & $0.0586(0.0595)^{+0.0068}_{-0.0077}$ \\
		$S_8$ & $0.7997(0.8011)^{+0.0078}_{-0.0079}$ & $0.8280(0.8253)^{+0.0096}_{-0.0103}$ & $0.8319(0.8275)^{+0.0101}_{-0.0101}$ \\
		\bottomrule[1.2pt]
	\end{tabular}
	\caption{Parameter constraints from the datasets of $\mathcal{D}+\mathrm{H0DN}$,
with the same conventions as in Table~\ref{tab:params_noh0}.}
	\label{tab:params_h0}
\end{table}

\begin{figure}[htb!]
	\centering
	\includegraphics[width=\textwidth]{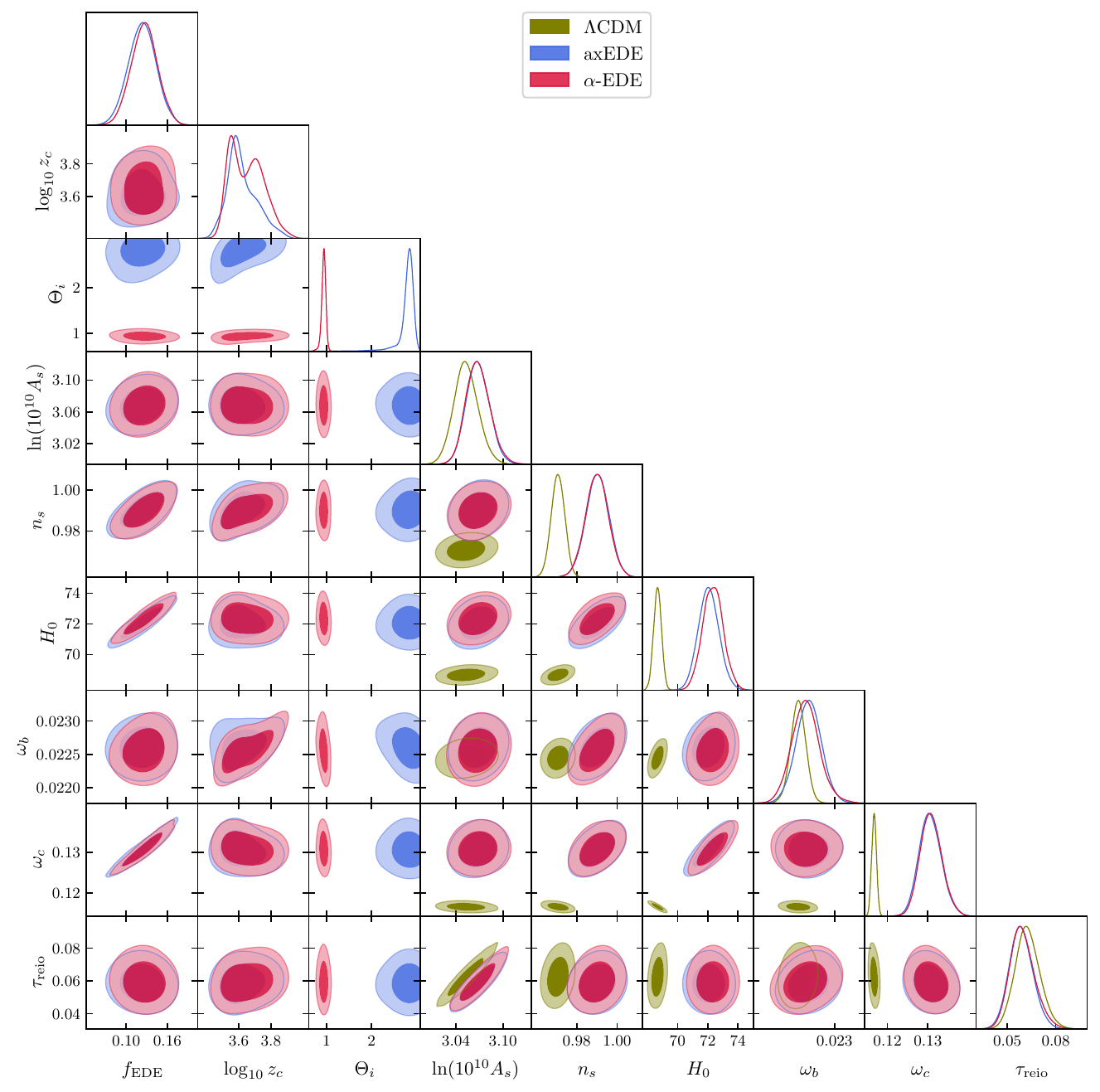}
	\caption{Marginalized distributions of the parameters shown for
$\Lambda$CDM (olive), axion-like EDE (blue), and $\alpha$-EDE (red),
using $\mathcal{D}+\mathrm{H0DN}$. Contours enclose $68\%$ and $95\%$
of the two-dimensional marginalized posterior probability.}
\label{fig:triangle}
\end{figure}

Tables~\ref{tab:params_noh0} and~\ref{tab:params_h0} also show that
the increases of $H_0$ in the two EDE models are accompanied by shifts in the cosmological parameters.
Take the datasets of $\mathcal{D}+\mathrm{H0DN}$ in Table~\ref{tab:params_h0} for example. 
Both of the two EDE models favor larger values of $\omega_c\simeq0.131$ and $n_s\simeq0.990$ compared to the $\Lambda$CDM.
These shifts are characteristic of the EDE models: a larger cold dark matter density helps
compensate the enhanced early integrated Sachs--Wolfe contribution,
while a larger $n_s$ adjusts the primordial spectrum so as to preserve the CMB fit
\cite{Poulin:2018cxd,Poulin:2023lkg,Vagnozzi:2021gjh,Ye:2021nej,Pedreira:2023qqt}.
In addition, the inferred clustering amplitude also increases to
$S_8=0.8280^{+0.0096}_{-0.0103}$ in the $\alpha$-EDE model and
$S_8=0.8319^{+0.0101}_{-0.0101}$ in the axEDE model respectively, compared with
the value of $S_8=0.7997^{+0.0078}_{-0.0079}$ in the $\Lambda$CDM.
The shift towards a higher clustering amplitude is common to
many models that increase the pre-recombination expansion rate,
which may be tested by weak-lensing and galaxy-clustering measurements 
\cite{DES:2026fyc,Li:2023tui,Wright:2025xka,Ivanov:2020ril}.

\begin{figure}
	\centering
	\includegraphics[width=0.85\textwidth]{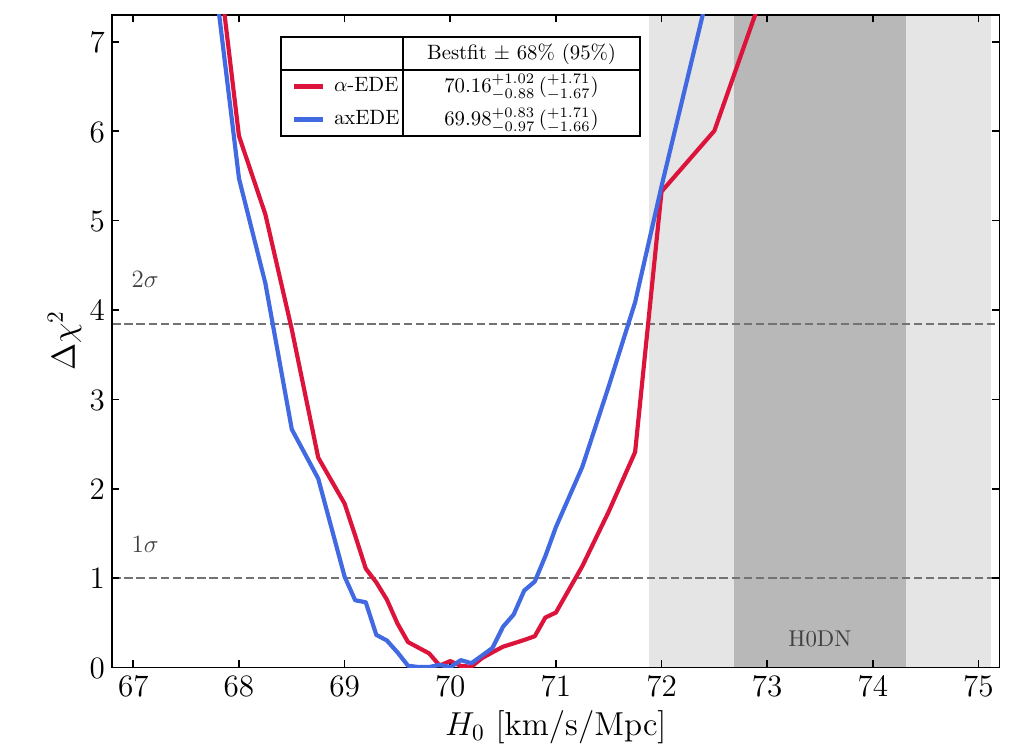}
	\caption{$H_0$ profile likelihoods from the datasets of $\mathcal{D}$ for the
$\alpha$-EDE (red) as compared to the axEDE (blue). Horizontal dashed lines
mark $\Delta\chi^2=1$ and $3.84$, corresponding to $1\sigma$ and $2\sigma$ one-parameter confidence intervals. 
The table therein lists the bestfit values together with $68\%$ and $95\%$
profile likelihood uncertainties. The grey bands refer to the H0DN measurement.}
\label{fig:h0profile}
\end{figure}

Figure~\ref{fig:triangle} shows the Bayesian constraints on the cosmological and model parameters in Table~\ref{tab:params_h0}.
One finds that most of the cosmological constraints are similar between the $\alpha$-EDE and axEDE model because of similar power-law limit of the potentials, while the model parameter constraints such as $z_c$ are different as a result of different transitions from the plateau to the origin of the potentials as previously mentioned. 

In order to check the prior-volume effects, 
we compare the $\mathcal{D}$-only posterior with the profile likelihood of $H_0$ as shown in Fig.~\ref{fig:h0profile}. 
The profile likelihood gives $H_0=70.16^{+1.02}_{-0.88}\,\mathrm{km\,s^{-1}\,Mpc^{-1}}$ in the $\alpha$-EDE model, 
compared to a value of $69.98^{+0.83}_{-0.97}\,\mathrm{km\,s^{-1}\,Mpc^{-1}}$ in the axEDE model. 
Relative to the Bayesian values of $H_0$ in Table~\ref{tab:params_noh0},
the profile likelihood values of $H_0$ is about $0.7\,\mathrm{km\,s^{-1}\,Mpc^{-1}}$ larger, and the marginalized posteriors have a smaller upper error and a longer lower tail, as a result of the larger prior volume near the $\Lambda$CDM limit, where the model becomes indistinguishable from the $\Lambda$CDM. 
The profile likelihood therefore indicates that the $\mathcal{D}$-only data prefer $H_0\simeq 70\,\mathrm{km\,s^{-1}\,Mpc^{-1}}$, 
with the lower Bayesian mean partly driven by the prior volume.

\begin{table}
	\centering
	\footnotesize
	\setlength{\tabcolsep}{5pt}
	\renewcommand{\arraystretch}{1.18}
	\resizebox{0.95\textwidth}{!}{%
	\begin{tabular}{@{}l*{6}{r}@{}}
		\toprule[1.3pt]
		Dataset
		& \multicolumn{2}{c}{$\Lambda$CDM}
		& \multicolumn{2}{c}{\textcolor{red!80!black}{$\alpha$-EDE}}
		& \multicolumn{2}{c}{\textcolor{blue!80!black}{axEDE}} \\
		\cmidrule(lr){2-3}\cmidrule(lr){4-5}\cmidrule(l){6-7}
		H0DN prior?
		& \textcolor{green!55!black}{\ding{51}} & \textcolor{red!80!black}{\ding{55}}
		& \textcolor{green!55!black}{\ding{51}} & \textcolor{red!80!black}{\ding{55}}
		& \textcolor{green!55!black}{\ding{51}} & \textcolor{red!80!black}{\ding{55}} \\
		\midrule
		NPIPE high-$\ell$ TTTEEE & 10550.03 & 10547.06 & 10549.65 & 10542.90 & 10547.92 & 10545.85 \\
		Planck low-$\ell$ TT & 22.72 & 23.13 & 20.65 & 21.50 & 20.80 & 20.82 \\
		Planck low-$\ell$ EE & 398.59 & 396.46 & 396.33 & 397.79 & 397.00 & 396.58 \\
		Planck lensing & 9.83 & 9.97 & 10.96 & 9.65 & 10.21 & 10.11 \\
		DESI DR2 & 10.40 & 13.09 & 10.58 & 11.39 & 10.35 & 11.89 \\
		Pantheon+ & 1406.66 & 1405.37 & 1405.58 & 1406.03 & 1406.93 & 1405.93 \\
		H0DN & 35.95 & $--$ & 1.02 & $--$ & 4.70 & $--$ \\
		\midrule
		total $\chi^2_{\rm min}$ & 12434.18 & 12395.08 & 12394.77 & 12389.27 & 12397.91 & 12391.18 \\
		\midrule
		\rowcolor{gray!6}
		$\Delta_{\rm Gauss}$ & \multicolumn{2}{c}{$6.26\sigma$} & \multicolumn{2}{c}{$3.13\sigma$} & \multicolumn{2}{c}{$3.39\sigma$} \\
		\rowcolor{gray!6}
		$\Delta_{\rm DMAP}$  & \multicolumn{2}{c}{$6.25\sigma$} & \multicolumn{2}{c}{$2.34\sigma$} & \multicolumn{2}{c}{$2.59\sigma$} \\
		\rowcolor{gray!6}
		$\Delta_{\rm shift}$ & \multicolumn{2}{c}{$6.26\sigma$} & \multicolumn{2}{c}{$3.24\sigma$} & \multicolumn{2}{c}{$2.95\sigma$} \\
		\midrule
		\rowcolor{gray!10}
		$\Delta$AIC & \multicolumn{2}{c}{$0.00$} & \multicolumn{2}{c}{$-33.41$} & \multicolumn{2}{c}{$-30.27$} \\
		\rowcolor{gray!10}
		$\ln \rm BF$    & \multicolumn{2}{c}{$0.00$} & \multicolumn{2}{c}{$+12.89$} & \multicolumn{2}{c}{$+13.56$} \\
		\bottomrule[1.3pt]
	\end{tabular}}
	\caption{The value of total $\chi^2$ in the $\Lambda$CDM, $\alpha$-EDE, and axEDE models for the datasets of $\mathcal{D}$ and $\mathcal{D}+\mathrm{H0DN}$ respectively. We show the five metrics for the models considered in the last five rows of the Table.}
\label{tab:chi2}
\end{table}

Table~\ref{tab:chi2} summarizes the goodness of fit and the tension measures for the three models. 
For the datasets of $\mathcal{D}+\mathrm{H0DN}$,
the value of total $\chi^2$ decreases by $\Delta\chi^2=-39.41 (-36.27)$ in the $\alpha$-EDE (axEDE) model relative to the $\Lambda$CDM.
The more negative the value of $\Delta\chi^2$, the better the fit.
The improvement mainly comes from the H0DN term, with $\Delta\chi^2_{\rm H0DN}=-34.93(-31.25)$  in the $\alpha$-EDE (axEDE) model.
For the datasets of $\mathcal{D}$, the fits of the two EDE models also improve over the $\Lambda$CDM, 
with $\Delta\chi^2=-5.81(-3.90)$ in the $\alpha$-EDE (axEDE) model.
Turning to the two statistics of model comparison, 
one finds that for the datasets of $\mathcal{D}+\mathrm{H0DN}$,
$\Delta\mathrm{AIC}=-33.41(-30.27)$ and $\ln\mathrm{BF}=+12.89(+13.56)$ in the $\alpha$-EDE (axEDE) model,
suggesting that the fits of the two EDE models are comparable to each other. 
A combination of the five metrics indicates that the $\alpha$-EDE model is a strong competitor to the axEDE model in reducing the Hubble tension.

\begin{figure}
	\centering
	\includegraphics[width=15cm, height=4cm]{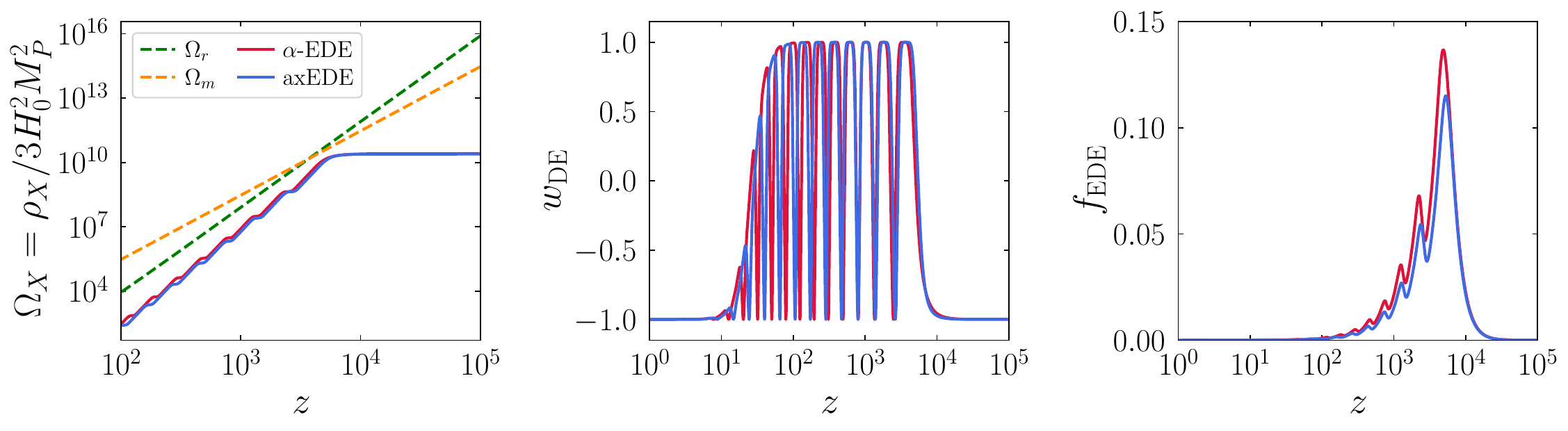}
	\caption{Evolution of the energy densities $\Omega_X=\rho_X/(3H_0^2M_P^2)$ (left), the total dark energy equation of state $w_{\rm DE}$ (middle) composed of the contributions of the EDE and the cosmological constant, and $f_{\rm EDE}(z)$ (right) as function of $z$ with the best-fit values of the $\alpha$-EDE model  in Table~\ref{tab:params_h0}.
In each plot, the result of $\alpha$-EDE model (in red) is compared to that of the axEDE model (in blue).}
\label{fig:bfbackground}
\end{figure}
\begin{figure}
	\centering
	\includegraphics[width=15cm, height=11cm]{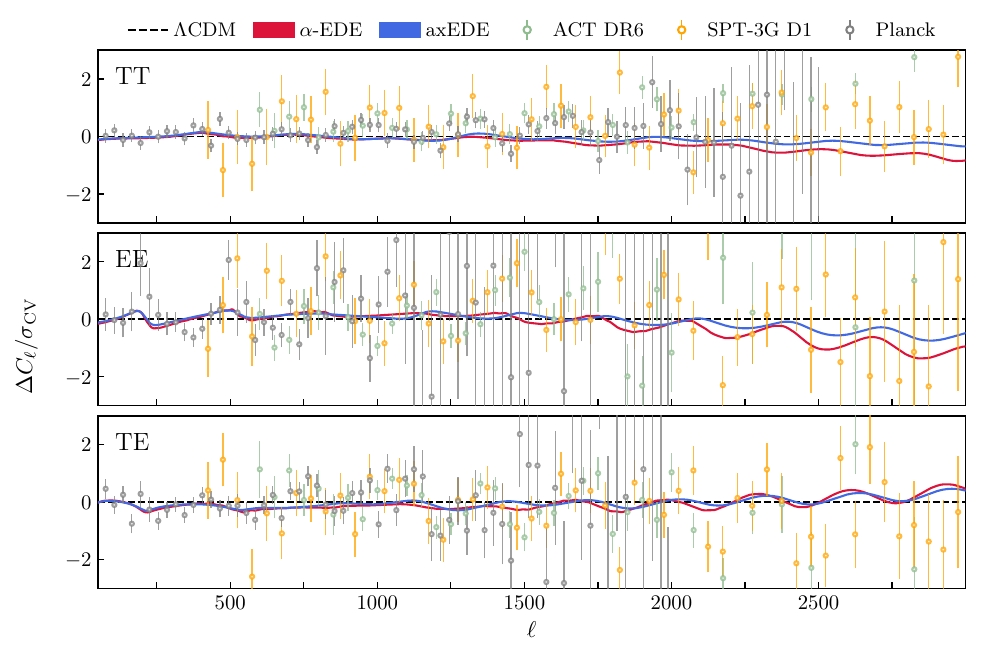}
	\caption{CMB TT, EE, and TE residuals, $\Delta C_\ell=C_\ell^{\rm model}-C_\ell^{\Lambda\rm CDM}$, relative to the $\Lambda$CDM best-fit spectra (black dashed), for the $\alpha$-EDE (red) and axion-like EDE (blue) best fits obtained from the $\mathcal{D}+\mathrm{H0DN}$ dataset. Residuals are normalized by the cosmic variance per multipole, $\sigma_{\rm CV}^{XX}=\sqrt{2/(2\ell+1)}\,C_\ell^{XX}$ for $X=T,E$, and $\sigma_{\rm CV}^{TE}=\sqrt{[C_\ell^{TT}C_\ell^{EE}+(C_\ell^{TE})^2]/(2\ell+1)}$, with $C_\ell$ the corresponding angular power spectra. Here, we show the Planck \cite{Planck:2018vyg}, ACT DR6 \cite{AtacamaCosmologyTelescope:2025blo}, and SPT-3G \cite{SPT-3G:2025bzu} data points for comparison.}
\label{fig:residuals}
\end{figure}

Finally, we discuss the future CMB tests of the $\alpha$-EDE model.
We use the best-fit values of the $\alpha$-EDE model  in Table~\ref{tab:params_h0} for illustration.
First, at the background level Fig.~\ref{fig:bfbackground} shows the evolutions of the energy densities $\Omega_{\rm{X}}$ with $X=\{\rm{r},\rm{m},\rm{EDE}\}$ (left),
the total dark energy equation of state $w_{\rm DE}$ (middle) composed of the EDE and the cosmological constant, 
and $f_{\rm{EDE}}$ (right) as function of $z$,
which are compared to the axEDE model. 
Relative to the axEDE model, the $\alpha$-EDE model gives the same asymptotic averaged equation of state $\langle w_\phi\rangle=1/2$ and dilution law $\langle\rho_\phi\rangle\propto a^{-9/2}$ in the oscillation regime,
but a higher peak value of $f_{\rm{EDE}}$. 
Second, at the perturbation level, Fig.~\ref{fig:residuals} shows the differences in the CMB spectra between the $\alpha$-EDE model and $\Lambda$CDM, which are compared to the results of the axEDE model.
One finds that the deviations from $\Lambda$CDM in the two EDE models are close at low and
intermediate multipoles, but become visible at high multipoles especially in TT and EE.
For illustration, we show the Planck \cite{Planck:2018vyg}, ACT DR6 \cite{AtacamaCosmologyTelescope:2025blo} and SPT-3G \cite{SPT-3G:2025bzu}  data points for comparison.

\section{Conclusion}
\label{con}

In this paper we have studied a new $\alpha$-EDE model in the framework of $\alpha$-attractors,
with a potential that has a plateau at large field values and a power-law behavior at small field values.  
Similar to the axEDE model, the scalar field remains frozen during the radiation era by the Hubble friction, 
until it becomes dynamical around the critical redshift $z_c\sim 10^{3.6}$. 
Subsequently, it  quickly rolls down the potential and injects energy into the cosmic fluid before the epoch of recombination,
which increases the expansion rate of the Universe relative to the $\Lambda$CDM. 
The transition from the plateau region to the power-law region is different from that of the axEDE model.

We have reported both the Bayesian and $H_0$ profile likelihood analysis on the $\alpha$-EDE model, 
which are compared to the axEDE model, using the same set of datasets composed of $\mathcal{D}$ and H0DN.
We have shown that (i) without the H0DN  likelihood, 
the $\alpha$-EDE model yields $H_0=69.43^{+0.70}_{-1.22}\,\mathrm{km\,s^{-1}\,Mpc^{-1}}$, slightly larger than 
the value of $H_0=69.32^{+0.63}_{-1.12}\,\mathrm{km\,s^{-1}\,Mpc^{-1}}$ in the axEDE model;
and (ii) including the H0DN  likelihood uplifts the inferred expansion rate to $H_0=72.34\pm0.66\,\mathrm{km\,s^{-1}\,Mpc^{-1}}$ in the $\alpha$-EDE model, larger than the value of $H_0=72.06^{+0.67}_{-0.68}\,\mathrm{km\,s^{-1}\,Mpc^{-1}}$ in the axEDE model.

In order to measure the goodness of fit, 
we have used five statistical metrics to compare the $\alpha$-EDE model to the axEDE model.
Specifically, for the datasets of $\mathcal{D}+\mathrm{H0DN}$ ($\mathcal{D}$),
we have shown that $\Delta\chi^2=-39.41(-5.81)$, 
$\Delta\mathrm{AIC}=-33.41$ and  $\ln\mathrm{BF}=+12.89$ in the $\alpha$-EDE model, 
compared to $\Delta\chi^2=-36.27(-3.90)$, $\Delta\mathrm{AIC}=-30.27$ and $\ln\mathrm{BF}=+13.56$ in the axEDE model.
Together with the complementary $H_0$ profile likelihood analysis,
these results suggest that the $\alpha$-EDE model is a strong competitor to the axEDE model in reducing the Hubble tension.

Finally, similar to the existing EDE models in the literature, 
the $\alpha$-EDE model can be tested by future measurements.
On one hand, the deviations of CMB TT and EE power spectra from the $\Lambda$CDM at high multipoles can help distinguish 
the $\alpha$-EDE model from the other EDEs such as the axEDE.
On the other hand, the higher clustering amplitude induced by the $\alpha$-EDE relative to the $\Lambda$CDM can be probed by the weak-lensing and galaxy-clustering measurements.

\section*{Acknowledgements}
We acknowledge the use of \texttt{CLASS\_EDE} \cite{Hill:2020osr}, \texttt{CLASS} \cite{Lesgourgues:2011re,Blas:2011rf}, \texttt{Cobaya} \cite{Torrado:2020dgo,cobaya2019}, \texttt{GetDist} \cite{Lewis:2019xzd}, \texttt{Prospect} \cite{Holm:2023uwa}, \texttt{tensiometer} \cite{Raveri:2018wln,Raveri:2019gdp} and \texttt{MCEvidence} \cite{Heavens:2017afc}.
The codes are available from the authors upon reasonable request.

\end{document}